\documentclass[aps,prl,reprint,superscriptaddress,longbibliography,letterpaper]{revtex4-2}
\usepackage{amsmath,amssymb,graphicx}
\usepackage{color}
\usepackage[colorlinks=true,pdfstartview=FitV,linkcolor=blue,citecolor=blue,urlcolor=blue]{hyperref}
\newcommand{\panelref}[2]{\hyperref[#1]{\ref*{#1}(#2)}}
\newcommand{\suppfigref}[1]{\textcolor{blue}{#1}}
\newcommand{\sectionlead}[1]{\textcolor{blue}{\textit{#1}}}

\begin{document}
\title{Quantized Cubic Invariant of Nonlinear Magnetoelectric Conductivity in Weyl Metals}
\author{Fuming Xu}
\affiliation{College of Physics and Optoelectronic Engineering, Shenzhen University, Shenzhen 518060, China}
\affiliation{Quantum Science Center of Guangdong-Hongkong-Macao Greater Bay Area, Shenzhen 518045, China}
\author{Longjun Xiang}
\affiliation{College of Physics and Optoelectronic Engineering, Shenzhen University, Shenzhen 518060, China}
\author{Baigeng Wang}
\affiliation{Department of Physics, Nanjing University, Nanjing, China}
\author{Jian Wang}
\email{jianwang@hku.hk}
\affiliation{College of Physics and Optoelectronic Engineering, Shenzhen University, Shenzhen 518060, China}
\affiliation{Quantum Science Center of Guangdong-Hongkong-Macao Greater Bay Area, Shenzhen 518045, China}
\affiliation{Department of Physics, The University of Hong Kong, Pokfulam Road, Hong Kong, China}
\begin{abstract}
Topological quantization of nonlinear conductivity in metals remains a rare phenomenon. Here, we uncover a quantized cubic invariant of nonlinear magnetoelectric conductivity arising from Zeeman quantum geometry in Weyl metals. The underlying current is quadratic in a dc electric field and linear in an oscillating magnetic field. For Weyl nodes with radial spin textures, a contraction of the conductivity tensor measures the quantized monopole flux associated with the anomalous Zeeman quantum metric. Remarkably, for an isolated, untilted physical-spin Weyl cone, the cubic invariant recovers its topological charge independently of the band velocities, even when this flux vanishes. The invariant vanishes for an orbital Weyl crossing between states of identical spin. This spin selectivity enables bulk quantization in a chiral lattice containing two Weyl nodes of opposite charges, as demonstrated in the small-pocket limit. Our findings establish nonlinear electrical transport as a probe of both Weyl topology and physical-spin geometry.
\end{abstract}
\maketitle

\sectionlead{Introduction.---}
Topological quantization of electrical response is a hallmark
of quantum matter, as exemplified by the integer and quantum
anomalous Hall effects~\cite{Klitzing1980,TKNN1982,Haldane1988,Chang2013}.
While conductance quantization also occurs in ballistic quantum
channels~\cite{Landauer1957,vanWees1988,Wharam1988},
quantization beyond linear response is far less common.
Kane~\cite{Kane2022} showed that the nonlinear three-terminal
conductance of a two-dimensional ballistic metal contains a
universal term determined by the Euler characteristic of the
Fermi sea, independently of Bloch-state quantum geometry,
motivating further studies of Fermi sea topology~\cite{TamKane2023,YangLi2026}.
The predicted quantization of the trace of the circular
photogalvanic injection tensor originates from Berry
curvature monopoles~\cite{deJuan2017}, stimulating optical
measurements and studies of interaction corrections~\cite{Rees2020,Ni2021,Avdoshkin2020}.
Quantized nonlinear electrochemical and Hall responses have
also been proposed for Weyl metals~\cite{FloresCalderon2021,Peshcherenko2024}.
Although the trace of the Berry curvature dipole is quantized
for an isolated Weyl pocket~\cite{MatsyshynSodemann2019}, it does not
contribute to the conventional dc nonlinear Hall
conductivity~\cite{SodemannFu2015}.
Nevertheless, quantized nonlinear bulk conductivities originating
from the quantum metric remain largely unexplored.

Quantum geometry of Bloch states, encoded in the Berry
curvature and quantum metric, profoundly influences electronic
transport~\cite{Provost1980,Berry1984,Xiao2010,LiuGeometry2025}.
Beyond the anomalous Hall conductivity~\cite{Haldane2004},
the Berry curvature dipole provides a mechanism for nonlinear
Hall transport~\cite{SodemannFu2015}, investigated experimentally
and in the presence of disorder~\cite{Ma2019,Kang2019,Du2019}.
The field-induced positional shift and Berry-connection
polarizability reveal quantum-metric-related nonlinear
responses~\cite{Gao2014,Liu2021,Liu2022}, with experimental
evidence in topological antiferromagnets~\cite{Wang2023,Gao2023}.
Of particular relevance is the $E^2B$ conductivity, quadratic
in electric field and linear in magnetic field, that underlies
electrical magnetochiral anisotropy~\cite{Rikken2001,Ideue2017,Tokura2018}.
Its connection to Berry curvature, Lorentz force, quantum
metric, and Zeeman-induced band deformation has been
explored~\cite{Mandal2022,Jiang2025,Fontana2025,Zhou2026},
but the resulting conductivities are generally nonuniversal.
Beyond the magnetic-moment-driven gyrotropic
effect~\cite{Zhong2016}, we recently introduced Zeeman quantum
geometry, relating momentum translation to spin rotation,
to describe an intrinsic gyrotropic magnetic
current~\cite{Xiang2025}.
In Weyl metals, the pseudospin describing a band crossing
may involve spin or orbital degrees of freedom, whereas
the Zeeman coupling probes physical spin directly.
Can Zeeman quantum geometry lead to a quantized nonlinear
conductivity, and what would such quantization reveal about
the microscopic character of the crossing states?

In this Letter, we uncover a quantized cubic invariant of the
Zeeman contribution to the nonlinear magnetoelectric
conductivity of order $E^2B$ in Weyl metals.
Weyl nodes are monopoles of Berry curvature~\cite{Wan2011,Burkov2011,Armitage2018},
and the radial spin textures found in chiral Weyl
materials~\cite{Chang2018,Gatti2020,Kim2025} provide a natural
setting for exploring the topology of Zeeman quantum geometry.
A static Zeeman field simply translates an ideal linear
Weyl cone whose pseudospin represents physical spin, so the
leading $E^2B$ response vanishes upon equilibration.
For a dc electric field, magnetic modulation above the
relaxation rate and below the relevant interband transition
frequencies isolates the geometric contribution.
Using quantum response theory, we relate a linear contraction
of the normalized conductivity tensor to the Fermi-surface
flux of the divergence of the anomalous Zeeman metric.
For a Weyl pocket with a radial physical-spin texture, this
flux is quantized by the Weyl charge.
For an isolated, untilted physical-spin Weyl cone, the cubic
invariant recovers the charge of that node without knowledge
of the velocity matrix, even when the metric flux vanishes.

Remarkably, the cubic invariant eliminates the dependence
on band velocities while retaining information about the
physical-spin character of the Weyl states.
For an isolated affine Weyl pocket with momentum-independent
projected spin matrices, its normalized magnitude is bounded
by unity. Saturation identifies a \emph{spin doublet} with the same orbital wave
function.
The invariant equals the Weyl charge $\chi=\pm1$ for such a
doublet and vanishes for an \emph{orbital doublet} whose two
states have the same spin.
This spin selectivity enables bulk quantization, as
demonstrated in the small-pocket limit of a chiral lattice
with two opposite-chirality Weyl nodes of identical energies
and relaxation times.

\sectionlead{Nonlinear magnetoelectric conductivity.---}
We consider the perturbation
$H'=eE_a(t)r^a-\lambda B_b(t)\Sigma^b$,
where $-e$ is the electron charge ($e>0$) and $\lambda$ is
the signed Zeeman energy per unit field.
In an orbital-spin product basis, the dimensionless
physical-spin operator is $\Sigma^b=I_{\rm orb}\otimes\sigma^b$,
where $I_{\rm orb}$ is the orbital identity and $\sigma^b$
are Pauli matrices. For a two-band physical-spin Hamiltonian,
$\Sigma^b=\sigma^b$. We exclude orbital magnetic coupling.
For two dc electric inputs and a magnetic field oscillating as
$e^{-i\omega t}$, we write the current as
$j^{i(3)}(\omega)=\Gamma^{i;b\,jk}(\omega)B_b(\omega)E_jE_k$,
where $\Gamma$ is the spin-Zeeman conductivity. Repeated indices
are summed, with no factorial for the electric inputs.

In the nonresonant regime $\hbar|\omega|,\hbar/\tau\ll\Delta_{\rm act}$,
where $\Delta_{\rm act}$ is the minimum relevant interband
energy separation near the Fermi surfaces, the length-gauge
density-matrix response~\cite{AversaSipe1995} contains two
intraband population poles giving rise to $\tau^2$.
The velocity contribution to the leading response combines the
second-order distribution correction
$(e\tau/\hbar)^2 E_jE_k\partial_j\partial_k f_n$
with the Zeeman velocity correction
$-\lambda B_b\partial_i s_n^b/\hbar$
(see Sec.~I of the \hypertarget{sm-first}{Supplemental Material (SM)}~\cite{Supplemental}), giving
\begin{equation}
\begin{split}
\Gamma_L^{i;b\,jk}&=\frac{e^3\lambda\tau^2}{\hbar^3} L_{ijk;b},\\
L_{ijk;b}&=\sum_n\int_{\mathbf k}(\partial_i s_n^b)
                      \partial_j\partial_k f_n .
\end{split}
\label{eq:L}
\end{equation}
Here $\tau$ is a constant relaxation time,
$s_n^b=\langle u_n|\Sigma^b|u_n\rangle$,
$f_n=f(\varepsilon_n)$, $\partial_i=\partial_{k_i}$, and
$\int_{\mathbf k}=\int_{\rm BZ}d^3k/(2\pi)^3$.

Relaxation toward field-dependent equilibrium at fixed $\mu$
adds an occupation term proportional to $(1-i\omega\tau)^{-3}$
[Eq.~\eqref{eq:frequency}]. For an ideal linear physical-spin
Weyl cone, this term cancels $\Gamma_L$ in the equilibrated
dc limit. In the window $\tau^{-1}\ll|\omega|\ll\Delta_{\rm act}/\hbar$,
magnetic modulation suppresses this term and isolates
$\Gamma_L$ to leading order. As in extracting the photogalvanic
injection coefficient~\cite{deJuan2017}, we factor out the
relaxation dependence. Quantization concerns specific
combinations of $L$.

To identify its geometric origin, we introduce the energy-unweighted
mixed Zeeman tensor~\cite{Xiang2025,Cui2026},
\begin{equation}
T_n^{Z,ab}=\sum_{m\ne n}r_{nm}^a\Sigma_{mn}^b,
\end{equation}
where $r_{nm}^a=i\langle u_n|\partial_a u_m\rangle$ and
$\Sigma_{mn}^b=\langle u_m|\Sigma^b|u_n\rangle$.
Completeness gives $\partial_a s_n^b=-2\operatorname{Im}T_n^{Z,ab}$.
Writing $\operatorname{Im}T_n^{Z,ab}
=g_n^{A,ab}-\tfrac12\Omega_n^{N,ab}$ gives the anomalous
Zeeman quantum metric and the normal Zeeman curvature,
\begin{equation}
\begin{split}
g_n^{A,ab}&=-\tfrac14(\partial_a s_n^b+\partial_b s_n^a),\\
\Omega_n^{N,ab}&=\tfrac12(\partial_a s_n^b-\partial_b s_n^a).
\end{split}
\label{eq:geom}
\end{equation}
The geometric conductivity is therefore
\begin{equation}
L_{ijk;b}=-2\sum_n\int_{\mathbf k}
(g_n^{A,ib}-\tfrac12\Omega_n^{N,ib})\partial_j\partial_k f_n .
\end{equation}
Integration by parts shows that $L$ is symmetric in $i,j,k$.
A transverse current can therefore arise without an
antisymmetric Hall response.
$L$ is even under time reversal and vanishes in
inversion-symmetric systems.

\sectionlead{Metric monopole and conductivity quantization.---}
In $L_\times=\sum_{a,b}L_{aab;b}$, the symmetry of
$\partial_a\partial_b f_n$ eliminates the antisymmetric
curvature $\Omega_n^{N,ab}$. Integration by parts gives
\begin{equation}
L_\times=2\sum_n\int_{\mathbf k}\mathcal B_{g,n}^a\partial_a f_n,
\qquad \mathcal B_{g,n}^a=\partial_b g_n^{A,ab}.
\end{equation}
At zero temperature, using
$\partial_a f_n=-\delta(\mu-\varepsilon_n)\partial_a\varepsilon_n$,
we obtain
\begin{equation}
L_\times=-\frac{2}{(2\pi)^3}\sum_n
\oint_{\mathrm{FS}_n}\boldsymbol{\mathcal B}_{g,n}
\cdot d\mathbf S_{\varepsilon,n},
\label{eq:flux}
\end{equation}
where $d\mathbf S_{\varepsilon,n}$ points from occupied to
unoccupied states. Thus $L_\times$ probes the Fermi-surface
flux of the metric-divergence field
(see Sec.~II of the SM).

We first consider an isotropic Weyl node with physical-spin Hamiltonian
\begin{equation}
H_\chi(\mathbf q)=\varepsilon_W I+
\chi D(q)\hat{\mathbf q}\cdot\boldsymbol\sigma ,
\label{eq:radial}
\end{equation}
where $\mathbf q=\mathbf k-\mathbf k_W$, $\chi=\pm1$ is the
Weyl charge, and $D(q)$ increases from zero. For the radial
spin texture $\mathbf s_n=n\chi\hat{\mathbf q}$ ($n=\pm1$),
Eq.~\eqref{eq:geom} gives $\Omega_n^N=0$,
$g_n^{A,ab}=-n\chi(\delta_{ab}-\hat q_a\hat q_b)/(2q)$, and
\begin{equation}
\boldsymbol{\mathcal B}_{g,n}=n\chi\frac{\hat{\mathbf q}}{q^2},
\qquad \nabla_{\mathbf q}\cdot\boldsymbol{\mathcal B}_{g,n}
=4\pi n\chi\,\delta^{(3)}(\mathbf q).
\label{eq:monopole}
\end{equation}
The equality $\boldsymbol{\mathcal B}_{g,n}
=-2\boldsymbol\Omega_n^{\rm Bl}$ relies on the radial spin texture.
A momentum-independent $120^\circ$ spin rotation at fixed Zeeman axes
changes the flux associated with the anomalous Zeeman
quantum metric from $4\pi\chi$ to zero while preserving
the Bloch Berry curvature and Bloch quantum metric pointwise
(see End Matter).

\begin{figure}[t!]
\includegraphics[width=0.95\columnwidth]{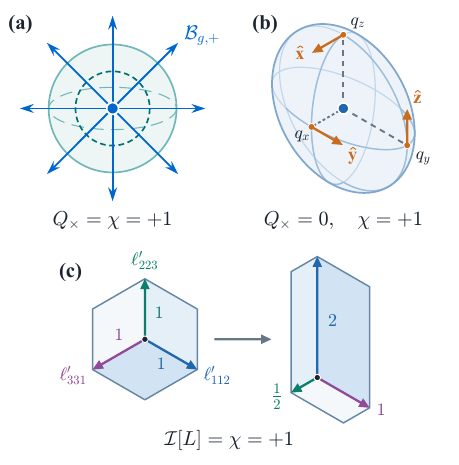}
\caption{Geometric origin of quantized nonlinear magnetoelectric conductivity.
(a) For a radial physical-spin Weyl node with $\chi=+1$, the metric-divergence
field $\boldsymbol{\mathcal B}_{g,+}$ (blue arrows) carries the same flux
$\Phi_g=4\pi\chi$ through Fermi surfaces at different chemical potentials
(solid and dashed circles), yielding $Q_{\times}=\chi$.
(b) For $V=v_0 O\,\mathrm{diag}(2,1,1)$, with
$O\mathbf{q}=(q_z,q_x,q_y)^T$ and $v_0>0$, the nonradial spin texture
(orange arrows) yields $Q_{\times}=0$ despite $\chi=+1$.
(c) Under the same affine deformation, the normalized conductivity
vectors $\boldsymbol{\ell}'_{112}$, $\boldsymbol{\ell}'_{223}$,
$\boldsymbol{\ell}'_{331}$ transform from
$(\hat{\mathbf{y}},\hat{\mathbf{z}},\hat{\mathbf{x}})$ to
$(2\hat{\mathbf{z}},\frac{1}{2}\hat{\mathbf{x}},\hat{\mathbf{y}})$.
Their signed volume remains unity, yielding $\mathcal{I}[L]=\chi$.
}
\label{fig1}
\end{figure}

The Fermi radius satisfies $D(q_F)=|\mu-\varepsilon_W|$.
The oriented area element
$d\mathbf S_{\varepsilon,n}=nq_F^2\hat{\mathbf q}\,d\Omega$
gives $\boldsymbol{\mathcal B}_{g,n}\cdot d\mathbf S_{\varepsilon,n}
=\chi\,d\Omega$. Electron and hole pockets therefore carry
the same flux $4\pi\chi$, yielding
\begin{equation}
Q_\times\equiv-\pi^2 L_\times=\chi,\quad
\Gamma_{L,\times}=-\frac{e^3\lambda\tau^2}{\hbar^3\pi^2}\chi .
\label{eq:trace}
\end{equation}
Here $\Gamma_{L,\times}=\sum_{a,b}\Gamma_L^{a;b\,ab}$.
Within Eq.~\eqref{eq:radial}, this result is independent of
the Fermi radius and radial dispersion in the isolated-pocket
regime [Fig.~\panelref{fig1}{a}].
Isotropy, permutation symmetry in $i,j,k$, and
Eq.~\eqref{eq:trace} fix the full tensor, giving
\begin{equation}
\mathbf j_L^{(3)}=-\frac{e^3\lambda\tau^2\chi}{15\pi^2\hbar^3}
\left[E^2\mathbf B+2(\mathbf E\cdot\mathbf B)\mathbf E\right].
\label{eq:isotropic-current}
\end{equation}
In units of $e^3\lambda\tau^2/\hbar^3$, the transverse
($\mathbf B\perp\mathbf E$) and longitudinal
($\mathbf B\parallel\mathbf E$) coefficients are
$-\chi/(15\pi^2)$ and $-\chi/(5\pi^2)$, respectively.

\sectionlead{Anisotropic Weyl nodes.---}
For an untilted physical-spin single-Weyl node, we consider the affine Weyl class
$H=\varepsilon_W I+D(p)\hat{\mathbf p}\cdot\boldsymbol{\sigma}$,
where $\mathbf p=V\mathbf q$, $p=|\mathbf p|$, $D$ increases from zero, and $V$ is a constant nonsingular real $3\times3$ matrix. The Weyl charge is $\chi=\operatorname{sgn}\det V$. Here $L_0=-1/(15\pi^2)$ denotes the normalized transverse conductivity of the $\chi=+1$ isotropic reference node in Eq.~\eqref{eq:isotropic-current}. Changing variables to $\mathbf p$ gives (End Matter)
\begin{equation}
L_{ijk;b}(V)=
L_0\frac{G_{ij}V_{bk}+G_{ik}V_{bj}+G_{jk}V_{bi}}
{|\det V|}.
\label{eq:affine}
\end{equation}
Here $G=V^TV$. In general, the metric-flux contraction $Q_\times$
is not quantized: for $V=v_0\operatorname{diag}(2,1,1)$
with $v_0>0$, one obtains $Q_\times=22/15$.

No fixed linear contraction yields a nonzero velocity-independent
constant for all $V$ (Sec.~III\,B of the SM). We therefore construct a cubic invariant
using the Levi-Civita symbol $\epsilon_{abc}$, with $\epsilon_{xyz}=1$,
\begin{equation}
\begin{split}
\mathcal D[L]&=\frac16
\epsilon_{i_1i_2i_3}\epsilon_{j_1j_2j_3}
\epsilon_{k_1k_2k_3}\epsilon_{b_1b_2b_3}
\prod_{r=1}^{3} L_{i_rj_rk_r;b_r},\\
\mathcal I[L]&=\sqrt[3]{\frac{\mathcal D[L]}{\mathcal D[\bar L]}},
\end{split}
\label{eq:invariant}
\end{equation}
where all indices are summed over $x,y,z$, $\bar L$ is the isotropic reference tensor for $\chi=+1$, and the cube root is real and signed. The reference value is $\mathcal D[\bar L]=60L_0^3$
(End Matter and Sec.~III of the SM). 
Under $\mathbf p=V\mathbf q$, the three antisymmetric
contractions over momentum indices supply a factor
$(\det V)^3$, while the three conductivity tensors
supply a factor $|\det V|^{-3}$. Consequently,
\[
\mathcal I[L]=\mathrm{sgn}(\det V)=\chi=\pm1
\]
for an isolated Fermi pocket surrounding a single-Weyl
node in the affine Weyl class described by Eq.~(\ref{eq:affine}).
The cubic invariant thus plays a dual role: it provides
a conductivity-based topological characterization of
the Weyl node and, at the same time, identifies a
quantized combination of nonlinear magnetoelectric
conductivity components that can be tested experimentally
without prior knowledge of the velocity matrix.
The distinction between the two quantities is
clear for $V=v_0O$, where $v_0>0$ and $O^TO=I_3$.
Here $O$ specifies the orientation of the spin texture relative
to the fixed Zeeman axes. Equations~\eqref{eq:affine}
and \eqref{eq:invariant} give $Q_\times=\operatorname{Tr}O/3$
and $\mathcal I[L]=\det O=\chi$, respectively.
For the cyclic permutation
$O\mathbf q=(q_z,q_x,q_y)^T$, all components
$L_{aab;b}$ vanish, whereas $L_{yxx;z}=L_0$ remains
nonzero. The cubic invariant thus remains quantized
through conductivity components not entering the
metric-flux contraction, yielding $\mathcal I[L]=1$
despite $Q_\times=0$. The same contrast occurs for the rotated anisotropic Weyl
pocket shown in Fig.~\panelref{fig1}{b}.

For the affine tensor in Eq.~(\ref{eq:affine}), we choose a proper
rotation $R$ such that $R^TGR$ is diagonal.
The conductivity tensor in this principal momentum
frame is defined by
$L'_{ijk;b}=R_{\alpha i}R_{\beta j}R_{\gamma k}
L_{\alpha\beta\gamma;b}$,
where $i,j,k=1,2,3$ and the Zeeman index $b=x,y,z$
remains unchanged. Introducing the normalized
conductivity vector
$\boldsymbol{\ell}'_{ijk}=(L'_{ijk;x},L'_{ijk;y},
L'_{ijk;z})^T/L_0$, Eq.~(\ref{eq:invariant}) reduces to
\begin{equation}
\mathcal I[L]=\sqrt[3]{\det[
\boldsymbol{\ell}'_{112},
\boldsymbol{\ell}'_{223},
\boldsymbol{\ell}'_{331}]}=\chi.
\label{eq:det_invariant}
\end{equation}
Thus the signed volume spanned by three normalized conductivity
vectors is quantized by the Weyl charge, as illustrated in
Fig.~\panelref{fig1}{c} (see End Matter).
For a lattice containing multiple Weyl nodes, we
denote by $L^{\rm BZ}$ the total conductivity tensor
obtained from Eq.~(\ref{eq:L}) over the entire Brillouin zone,
in contrast to $L$ for an individual Weyl pocket.
The cubic invariant must be evaluated from this
total tensor rather than by summing the invariants
of individual pockets.

\sectionlead{Magnetic-modulation window.---}
For relaxation to the field-dependent equilibrium at fixed $\mu$, the leading nonresonant contribution to $\Gamma$ is
\begin{equation}
\Gamma_{\rm D}^{i;b\,jk}(\omega)=
\frac{e^3\lambda\tau^2}{\hbar^3}
\left[L_{ijk;b}+\frac{M_{ijk;b}}{(1-i\omega\tau)^3}\right].
\label{eq:frequency}
\end{equation}
Here $M$ arises from the change of equilibrium occupations
(Sec.~I E of the SM). The window $\tau^{-1}\ll|\omega|\ll\Delta_{\rm act}/\hbar$ suppresses the $M$ term and isolates $\Gamma_L$. By contrast, an ideal linear physical-spin Weyl cone has $L+M=0$ in the fully equilibrated dc limit: a static Zeeman term simply translates the cone. We focus on the modulation window; the general
frequency-dependent and static responses, together
with an independent numerical verification, are
discussed in Secs.~I, IV, and VI of the SM.

\begin{figure}[t!]
\includegraphics[width=0.95\columnwidth]{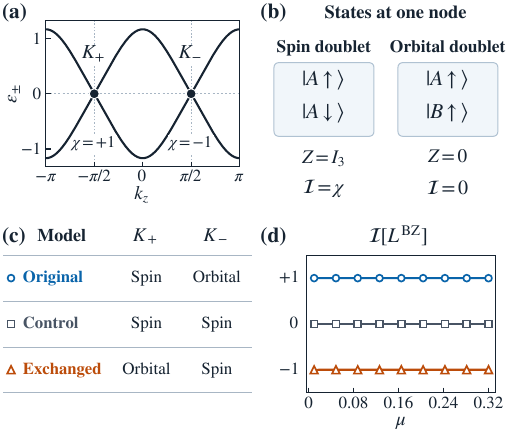}
\caption{Bulk quantization in a two-node lattice.
  (a) Band spectrum along $k_z$ at $k_x=k_y=0$. The Weyl nodes
  $K_\pm$ carry charges $\chi_\pm=\pm1$.
  (b) Crossing states, $Z_\ell$, and $\mathcal I$ for a spin or
  orbital doublet at a single affine Weyl node.
  (c) Doublets at $K_+$ and $K_-$ in three models with identical
  band energies and Weyl charges.
  (d) Bulk invariant $\mathcal I[L^{\mathrm{BZ}}]$ versus chemical
  potential $\mu$. Matching symbols identify the models in (c). We use $\mathbf v=(2,1,1)$ and $w=1$
  (see Sec.~V of the SM).}
\label{fig2}
\end{figure}

\sectionlead{Quantization with multiple Weyl nodes.---}
Both $Q_\times$ and $\mathcal I$ are time-reversal-even
pseudoscalars. A necessary symmetry condition for a
nonzero bulk invariant is therefore the absence of
improper spatial operations in the magnetic point
group, including those combined with time reversal.
This restricts our attention to structurally or
magnetically chiral Weyl materials, but does not
guarantee quantization.

A sufficient electronic-structure condition for
the quantized bulk limit is that an affine
physical-spin Weyl pocket dominates the nonlinear
Zeeman conductivity, while the net contribution
from the remaining pockets vanishes in this limit.
More generally, $N$ equivalent active pockets with
identical conductivity tensors yield
$\mathcal I[NL]=N\chi$.
We show below that such selectivity can arise from
the physical-spin character of the Weyl states,
without resonant Pauli blocking~\cite{deJuan2017}
or node-dependent relaxation
times~\cite{Peshcherenko2024}.

This selectivity follows because the Zeeman field couples to
physical spin, whereas the Weyl crossing may have orbital character.
We denote the two crossing states of Weyl node $\ell$ by
$|\ell,r\rangle$ ($r=1,2$). The physical-spin operator
$\Sigma^b$ projected onto this two-dimensional subspace
is a $2\times2$ matrix $\Sigma_\ell^b$, with elements
$(\Sigma_\ell^b)_{rs}
=\langle\ell,r|\Sigma^b|\ell,s\rangle$.
It can be written as
$\Sigma_\ell^b=z_{\ell0}^b I_2
+Z_{\ell,b\alpha}\varsigma^\alpha$,
where $\varsigma^\alpha$ are the Pauli matrices acting
within the Weyl subspace, irrespective of the spin
or orbital character of the crossing states.
For an affine Weyl pocket with momentum-independent
projected spin matrices, the scalar part does not
contribute to the conductivity, and the cubic invariant
becomes (see End Matter and Sec.~III E of the SM)
\begin{equation}
\mathcal I[L^{(\ell)}]=\chi_\ell\sqrt[3]{\det Z_\ell}.
\label{eq:projected-invariant}
\end{equation}
The cubic invariant thus probes both the Weyl charge and the
physical spin of the crossing states. To illustrate how this spin
selectivity leads to bulk quantization, we consider a periodic
lattice model (see End Matter and the SM).
The same two bands cross at $K_\pm=(0,0,\mp\pi/2)$, forming two
Weyl nodes of opposite charges $\chi_\pm=\pm1$ with equal energies
and relaxation times [Fig.~\panelref{fig2}{a}].

The two degenerate states at each node form a doublet
[Fig.~\panelref{fig2}{b}]. For a spin doublet
$\{|A{\uparrow}\rangle,|A{\downarrow}\rangle\}$ in the same
orbital, the projected spin operators are Pauli matrices.
Thus $Z_\ell=I_3$ and Eq.~\eqref{eq:projected-invariant} gives
$\mathcal I[L^{(\ell)}]=\chi_\ell$.
For an orbital doublet
$\{|A{\uparrow}\rangle,|B{\uparrow}\rangle\}$ with the same
spin, the projected spin operators are $(0,0,I_2)$, giving
$Z_\ell=0$ and $\mathcal I[L^{(\ell)}]=0$. Since the physical
spin is fixed throughout this subspace, the leading Zeeman
contribution of this pocket to the nonlinear magnetoelectric
conductivity vanishes component by component [Eq.~\eqref{eq:L}].

Figure~\panelref{fig2}{c} compares three models with identical
band energies and Weyl charges. In the original model, the states
at $K_+$ form a spin doublet and those at $K_-$ form an orbital
doublet. An improper spatial symmetry would exchange the nodes
while preserving the rank of $Z_\ell$. The different ranks of
$Z_+=I_3$ and $Z_-=0$ rule out such a symmetry.
We add the two pocket tensors, $L^{\mathrm{BZ}}=L^++L^-$, before
evaluating the invariant. As the pockets shrink, $L^-\to0$ and
the spin doublet at $K_+$ determines the bulk limit,
\begin{equation}
  \lim_{|\mu|\to0}\mathcal I[L^{\mathrm{BZ}}]=\chi_+=+1 .
  \label{eq:weyl-bulk-limit}
\end{equation}
Here $\mu$ is measured from the common nodal energy. The limit
assumes $k_{\mathrm B}T,\hbar/\tau,\hbar|\omega|\ll|\mu|$
and $|\omega|\tau\gg1$.

The upper curve in Fig.~\panelref{fig2}{d} approaches the limit in Eq.~(\ref{eq:weyl-bulk-limit}).
In the control model (middle curve), each node hosts a spin doublet.
The reflection $k_z\mapsto-k_z$ at fixed spin axes leaves the spin
texture unchanged and reverses the sign of the invariant, forcing
it to vanish (see End Matter). Exchanging the doublets of the
original model places the spin doublet at $K_-$. The bulk invariant
then approaches $\chi_-=-1$ (lower curve). Thus exchanging the
doublets reverses the sign of the bulk invariant without changing
either Weyl charge.

\sectionlead{Experimental realization.---}%
To measure the nonlinear magnetoelectric conductivity in the
nonresonant regime, one can apply a dc electric field and a weak magnetic
modulation in the frequency window of Eq.~\eqref{eq:frequency}.
After subtracting the zero-electric-field signal, one isolates the
current component at $\omega$ that is even in $\mathbf E$ and odd in
$\mathbf B$. For a physical-spin Weyl cone with diagonal $V$, three transverse measurements
suffice to evaluate Eq.~\eqref{eq:det_invariant} after calibrating
$\lambda$ and $\tau$. The fields $(\mathbf E,\mathbf B)$ are oriented successively
along $(x,y)$, $(y,z)$, and $(z,x)$, with the current measured along
$\mathbf B$ in each case. A general tensor requires additional
field orientations (see Sec.~VII of the SM).
Orbital and inductive contributions with the same field parity
must be separated, for example by independently modulating the
Zeeman or exchange coupling with a calibrated amplitude.

Applying this test to real materials requires characterizing the
physical-spin matrices and the conductivity contributions of all
Fermi pockets. Trigonal Te provides a first benchmark.
Spin-resolved photoemission has characterized its Weyl spin
textures~\cite{Gatti2020}, and electrical magnetochiral anisotropy
has been measured~\cite{RikkenTe2019}. Once the contributing
Fermi pockets are identified, the predicted tensor relations can
be tested.

The noncollinear Weyl magnet CeAlSi~\cite{YangCe2021} is a
candidate for testing the spin selectivity between Weyl nodes
illustrated in Fig.~\ref{fig2}. Its magnetic point group
$2'$ permits the pseudoscalar~\cite{CeAlSiMagndata}. Establishing
whether this mechanism operates in CeAlSi requires determining
the physical-spin projections at the individual Weyl nodes.

Magnetic modulation can also select between two concentric Fermi
sheets surrounding a single Weyl node. When
$\Delta_{\rm in}\ll\hbar|\omega|\ll\Delta_{\rm out}$, the outer
sheet can dominate the response (see End Matter).
First-principles calculations identify a nearly radial
physical-spin valence doublet at $H$ in $4\%$ hydrostatically
compressed K$_2$Sn$_2$O$_3$. For $0.1$~ppm Mn on Sn sites,
we use a DFT-constrained collision model that includes both Fermi
sheets at finite temperature. With calibrated spin-exchange
modulation at $\omega/(2\pi)=30$~GHz and a temperature of
$50$~mK, the model predicts $|\mathcal I_\omega+1|<0.009$
over $|\mu-\varepsilon_W|\leq5~\mu$eV, where $\mathcal I_\omega$ is
the cubic invariant of the normalized in-phase conductivity
(see End Matter). This prediction assumes a transport lifetime of
$\tau_1\simeq82$~ps and the bath relaxation conditions of
Sec.~X of the SM (Fig.~\suppfigref{S5}).

Microwave spin control near $40$~GHz at a base temperature of
$50$~mK~\cite{Veldhorst2014} and measurements below $100$~mK
at pressures above $10$~GPa~\cite{Palmer2015} have been
demonstrated. The chemical-potential window corresponds to a
hole-density tolerance of approximately $3\%$. Comparable hole
densities and mobilities in ZrTe$_5$~\cite{WangZrTe2018}, a
transport lifetime of $210$~ps in Cd$_3$As$_2$~\cite{LiangCdAs2015},
and sub-percent local density variations and $\mu$eV-scale
potential noise in semiconductor nanostructures~\cite{Chung2019Density,Connors2022ChargeNoise}
provide further experimental precedents.

\sectionlead{Summary.---}
We have uncovered a new mechanism of nonlinear conductivity quantization originating from Zeeman quantum geometry. For an isolated affine Weyl pocket with a spin doublet, the cubic invariant recovers the Weyl charge even when the metric flux vanishes. In our two-node lattice, spin selectivity enables bulk quantization in the small-pocket limit despite zero total Weyl charge. These results reveal topological information in higher-rank response tensors and offer an electrical probe of Weyl spin character.

\begin{acknowledgments}
This work is supported by the National Natural Science Foundation of China (Grants No. 12674063, No. 12574054, and No. 12404059) and the National Key Research and Development Program of China (Grant No. 2022YFA1403601).
\end{acknowledgments}

\onecolumngrid
\section*{END MATTER}
\twocolumngrid
\setcounter{equation}{0}
\renewcommand{\theequation}{A\arabic{equation}}
\renewcommand{\theHequation}{endmatter.\arabic{equation}}

\sectionlead{Quantization of the cubic conductivity invariant.---}
Rotational symmetry of the $\chi=+1$ reference node
and the permutation symmetry of its momentum indices give
\begin{equation}
\bar L_{\alpha\beta\gamma;b}
=L_0(\delta_{\alpha\beta}\delta_{\gamma b}
+\delta_{\alpha\gamma}\delta_{\beta b}
+\delta_{\beta\gamma}\delta_{\alpha b}).
\label{eq:reference}
\end{equation}
Since $\bar L_\times=15L_0$, Eq.~(\ref{eq:trace}) fixes
$L_0=-1/(15\pi^2)$. Changing variables to
$\mathbf p=V\mathbf q$ transforms the three momentum
derivatives and the integration measure, but leaves
the fixed Zeeman index unchanged:
\begin{equation}
L_{ijk;b}(V)=
\frac{V_{\alpha i}V_{\beta j}V_{\gamma k}}{|\det V|}
\bar L_{\alpha\beta\gamma;b}.
\label{eq:transform}
\end{equation}
This yields Eq.~(\ref{eq:affine}). Each of the first three
Levi-Civita symbols in Eq.~(\ref{eq:invariant}) contributes $\det V$,
using $\epsilon_{ijk}V_{\alpha i}V_{\beta j}V_{\gamma k}
=(\det V)\epsilon_{\alpha\beta\gamma}$. Hence
$\mathcal D[L(V)]/\mathcal D[\bar L]=\chi$.
To evaluate $\mathcal D[\bar L]$, we fix the ordering
$(b_1,b_2,b_3)=(x,y,z)$. The six permutations cancel
the factor $1/6$. 
Inserting Eq.~\eqref{eq:reference}, the 27 products of Kronecker-delta
pairings fall into three classes: all three pairings
identical, exactly two identical, and all three different.
Their respective contributions are $3\times6$,
$18\times2$, and $6\times1$, giving a total of 60.

In the principal momentum frame of Eq.~(\ref{eq:det_invariant}), we write
$V'=VR$, with $\det R=1$ and $R^TGR$ diagonal.
The columns of $V'$ are denoted by $\mathbf V'_i$ and their
squared lengths by $g_i$. Equation~(\ref{eq:affine}) gives
$\boldsymbol\ell'_{iij}=g_i\mathbf V'_j/|\det V|$
for $i\ne j$. Since $g_1g_2g_3=|\det V|^2$,
\begin{equation}
\det[\boldsymbol\ell'_{112},\boldsymbol\ell'_{223},
\boldsymbol\ell'_{331}]
=\frac{g_1g_2g_3\det V'}{|\det V|^3}=\chi.
\label{eq:em-principal-det}
\end{equation}

Under an orthogonal spatial operation $O$, the three
momentum indices of $L$ transform as polar indices
and its Zeeman index as axial. Thus $L_\times$ acquires
$\det O$, while the axial factors and the four
Levi-Civita symbols give
$\mathcal D[L]\mapsto(\det O)^7\mathcal D[L]
=(\det O)\mathcal D[L]$.
Under time reversal, spin and momentum both reverse,
leaving Eq.~(\ref{eq:L}) unchanged. Hence $Q_\times$ and
$\mathcal I$ are time-reversal-even pseudoscalars.

\sectionlead{Physical-spin projection and conductivity quantization.---}
Let $P_\ell$ project onto the two crossing states
of Weyl node $\ell$. The spin operator restricted to
this subspace is represented by
\begin{equation}
\Sigma_\ell^b=z_{\ell0}^b I_2+
Z_{\ell,b\alpha}\varsigma^\alpha ,
\label{eq:project}
\end{equation}
where $(\Sigma_\ell^b)_{rs}
=\langle\ell,r|\Sigma^b|\ell,s\rangle$.
For an affine Weyl pocket with constant projected spin
matrices, $s_n^b=z_{\ell0}^b+nZ_{\ell,b\alpha}\hat p_\alpha$.
The constant part drops out of Eq.~(\ref{eq:L}); hence $Z_\ell$
transforms only the Zeeman index of the tensor.
The fourth Levi-Civita symbol in Eq.~(\ref{eq:invariant}) supplies
$\det Z_\ell$, giving
\begin{equation}
\begin{split}
L^{(\ell)}_{ijk;b}
&=Z_{\ell,ba}L_{ijk;a}(V_\ell),\\
\mathcal I[L^{(\ell)}]
&=\chi_\ell\sqrt[3]{\det Z_\ell}.
\end{split}
\label{eq:projected-invariant-end}
\end{equation}
For any unit vector $\mathbf u$, the eigenvalues of the
projected $\mathbf u\cdot\boldsymbol\Sigma$ are
$\mathbf u\cdot\mathbf z_{\ell0}\pm|Z_\ell^T\mathbf u|$.
The physical-spin normalization bounds these eigenvalues
between $-1$ and $1$. Thus
$|Z_\ell^T\mathbf u|+|\mathbf u\cdot\mathbf z_{\ell0}|\le1$,
implying $|\det Z_\ell|\le1$ and
$|\mathcal I[L^{(\ell)}]|\le1$.
Saturation requires $Z_\ell$ orthogonal and
$\mathbf z_{\ell0}=0$. Then
$(P_\ell\Sigma^bP_\ell)^2=P_\ell$ and
\[
P_\ell\Sigma^b(1-P_\ell)\Sigma^bP_\ell=0.
\]
Consequently $[P_\ell,\Sigma^b]=0$ for every $b$.
In orbital-spin space, the rank-two projector must
therefore have the form $P_\ell=|A\rangle\langle A|\otimes I_2$.
The projected matrices retain the full physical-spin
Pauli algebra, fixing $\det Z_\ell=1$. This establishes
the electrical signature of a physical-spin Weyl point
for an individual affine pocket.
While $Z_\ell=0$ eliminates the entire tensor,
$\det Z_\ell=0$ alone need not do so.

\sectionlead{Lattice realization of bulk quantization.---}
Setting the lattice constant and energy unit to unity,
we use a higher-order version of the two-node model of
Ref.~\cite{Ominato2016} as a building block:
\begin{equation}
\begin{split}
H_2(\mathbf k)&=\mathbf h\cdot\boldsymbol\sigma,\qquad
F(t)=t+t^3/6,\\
h_x&=v_x F(\sin k_x),\quad h_y=v_y F(\sin k_y),\\
h_z&=v_z F(\cos k_z)+wW^2,\\
W&=2-\cos k_x-\cos k_y.
\end{split}
\label{eq:lattice-h}
\end{equation}
For $v_a>0$ and $4w>7v_z/6$ its only nodes are
$K_\pm=(0,0,\mp\pi/2)$, with linear velocity
matrices $V_\pm=\operatorname{diag}(v_x,v_y,\pm v_z)$
and charges $\chi_\pm=\pm1$.
The choice $F(\sin k)=9\sin k/8-\sin(3k)/24$
follows the improved lattice-fermion discretization
of Refs.~\cite{Naik1989,Bowman2002}. It removes the
cubic corrections to the sine and cosine terms near
the nodes, while $wW^2$ excludes additional zeros
without introducing quadratic corrections near the nodes.

In the basis $(|A\uparrow\rangle,|A\downarrow\rangle,
|B\uparrow\rangle,|B\downarrow\rangle)$, we construct
the four-band Hamiltonian
\begin{equation}
H_4(\mathbf k)=U_\alpha
[H_2(\mathbf k)\oplus\operatorname{diag}(\Delta_1,\Delta_2)]
U_\alpha^\dagger ,
\label{eq:H4}
\end{equation}
where $\Delta_1\ne\Delta_2$ are above the dispersive-band
spectrum. The periodic mixing is
\begin{equation}
\begin{split}
U_\alpha&=1\oplus
\begin{pmatrix}\cos\alpha&-\sin\alpha\\
\sin\alpha&\cos\alpha\end{pmatrix}\oplus1,\\
\alpha(k_z)&=\frac{\pi}{2}(3u^2-2u^3),\qquad
u=\frac{1+\sin k_z}{2}.
\end{split}
\label{eq:U}
\end{equation}
The physical-spin operator $\Sigma^b=I_{\rm orb}
\otimes\sigma^b$ is held fixed.
The two dispersive bands retain the energies
$\varepsilon_n=n|\mathbf h|$ ($n=\pm1$), while their
physical-spin expectation becomes
\begin{equation}
\begin{split}
\mathbf s_n&=(c\,t_{n,x},\,c\,t_{n,y},
\,1-c^2+c^2t_{n,z}),\\
c&=\cos\alpha,\qquad \mathbf t_n=n\hat{\mathbf h}.
\end{split}
\label{eq:project-h4}
\end{equation}
At $K_+$, $\alpha=0$ gives the physical-spin
crossing $(|A\uparrow\rangle,|A\downarrow\rangle)$.
At $K_-$, $\alpha=\pi/2$ gives the same-spin
orbital crossing $(|A\uparrow\rangle,|B\uparrow\rangle)$.
The variation of $\alpha$ about either node starts
at fourth order in $q_z$. Thus the latter pocket's
entire tensor vanishes asymptotically, whereas the
former approaches the affine physical-spin result,
yielding Eq.~(\ref{eq:weyl-bulk-limit}).

For Fig.~\ref{fig2} we use $\mathbf v=(2,1,1)$ and $w=1$.
At zero temperature, integrating Eq.~(\ref{eq:L}) by parts
gives the pocket contribution
\begin{equation}
L^{(\ell)}_{ijk;b}=
\oint_{\mathrm{FS}_\ell}\frac{dS}{(2\pi)^3}
\frac{(\partial_i\partial_j s_n^b)\partial_k\varepsilon_n}
{|\nabla_{\mathbf k}\varepsilon_n|}.
\label{eq:em-fs}
\end{equation}
We sum both pocket tensors before evaluating the cubic
invariant. The full-zone integration and finite-pocket
corrections are discussed in the SM.
The small-pocket limit is understood within the clean
nonresonant regime.

For the three rows of Fig.~\panelref{fig2}{c}, we use
$\alpha(k_z)$ of Eq.~\eqref{eq:U}, $0$, and
$\pi/2-\alpha(k_z)=\alpha(-k_z)$, respectively, in Eq.~\eqref{eq:H4}.
We keep the physical-spin operators fixed. Since $H_2$ is even
in $k_z$, replacing $\alpha(k_z)$ by $\alpha(-k_z)$ reflects
the spin texture in momentum space [Eq.~\eqref{eq:project-h4}]. With
the reflection $\mathsf M_z=\mathrm{diag}(1,1,-1)$, Eq.~\eqref{eq:em-fs} gives
\[
  \widetilde L_{ijk;b}=(\mathsf M_z)_{ii'}(\mathsf M_z)_{jj'}(\mathsf M_z)_{kk'}L_{i'j'k';b},
\]
where $L$ and $\widetilde L$ denote the bulk tensors before and after
reflection. The spin index $b$ is unchanged. The three momentum
contractions in Eq.~\eqref{eq:invariant} supply a factor $(\det\mathsf M_z)^3=-1$, so
$\mathcal I[\widetilde L]=-\mathcal I[L]$. This explains the sign reversal
between the original and exchanged models in
Fig.~\panelref{fig2}{d} even at finite pocket size.
For the control model, $\alpha\equiv0$ gives $\widetilde L=L$, hence
$\mathcal I[L]=0$.

\sectionlead{Dynamical selection of Fermi sheets.---}
We consider the isotropic physical-spin Hamiltonian
$H=(\varepsilon_W+u q^2)I_2+\chi a\mathbf q\cdot\boldsymbol\sigma$,
where $u=\hbar^2/(2m)>0$ and $a>0$.
Its two concentric Fermi sheets have opposite nonresonant
tensors, $L^{\rm in}=\chi\bar L$ and $L^{\rm out}=-\chi\bar L$.
For the normalized full conductivity
$\mathcal L=\hbar^3\Gamma/(e^3\lambda\tau^2)$,
the leading two-population-pole term with the exact magnetic
resolvent is
\begin{equation}
\begin{split}
\mathcal L^{\rm pp}_{ijk;b}(\omega,\tau)
&=\sum_n\int_{\mathbf q}
\mathcal F(q,\omega)(\partial_i s_n^b)\partial_j\partial_k f_n,\\
\mathcal F(q,\omega)
&=\frac{\Delta(q)^2}
{\Delta(q)^2+[\hbar(\tau^{-1}-i\omega)]^2},
\qquad \Delta(q)=2aq .
\end{split}
\label{eq:dynamic-sheet-selection}
\end{equation}
Here $\int_{\mathbf q}=\int d^3q/(2\pi)^3$ in the continuum model.
Radial integration yields the two tensor weights
$\mathcal F_F(4\mathcal F_F-3)$ and $\mathcal F_F(2-\mathcal F_F)$,
where $\mathcal F_F$ is evaluated at each Fermi radius.
In the resolved-sheet limit,
$\hbar/\tau,k_BT\ll\Delta_{\rm in}
\ll\hbar|\omega|\ll\Delta_{\rm out}$,
the inner tensor vanishes asymptotically and the outer
tensor approaches $-\chi\bar L$. Hence the leading
in-phase invariant
$\mathcal I_\omega=\mathcal I[\mathrm{Re}\,\mathcal L]$
approaches $-\chi$.
The full spin-Zeeman response calculation for the
K$_2$Sn$_2$O$_3$ conduction-band model
\cite{HeXuLaw2021} confirms this mechanism
(see Secs.~VIII and IX of the SM).

The resolved-sheet hierarchy is a sufficient condition
for the preceding analytical limit, but it is not necessary
for near quantization of the full response.
For the compressed valence doublet of $\mathrm{K_2Sn_2O_3}$,
the relevant scales at $30\,\mathrm{GHz}$ instead satisfy
$\Delta_{\rm in},k_BT,G_l\ll\hbar|\omega|\ll\Delta_{\rm out}$,
where $G_l=\hbar/\tau_l$ denotes the relaxation width of the $l$th
angular harmonic. Here $\hbar|\omega|\simeq124\,\mu\mathrm{eV}$,
$G_l\simeq8\,\mu\mathrm{eV}$, and
$\Delta_{\rm out}\simeq0.957\,\mathrm{meV}$.
The inner sheet need not be resolved relative to thermal
and relaxation broadening. The full finite-temperature
calculation, including both Fermi sheets and all field
orderings within the specified collision model, yields
the near-quantized in-phase spin-exchange response
reported in the Letter (see Sec.~X and Fig.~\suppfigref{S5} of
the SM).

\begin{thebibliography}{99}

\bibitem{Klitzing1980}
K.~von Klitzing, G.~Dorda, and M.~Pepper,
New method for high-accuracy determination of the fine-structure constant based on quantized Hall resistance,
\href{https://doi.org/10.1103/PhysRevLett.45.494}{Phys. Rev. Lett. \textbf{45}, 494 (1980)}.

\bibitem{TKNN1982}
D.~J.~Thouless, M.~Kohmoto, M.~P.~Nightingale, and M.~den Nijs,
Quantized Hall conductance in a two-dimensional periodic potential,
\href{https://doi.org/10.1103/PhysRevLett.49.405}{Phys. Rev. Lett. \textbf{49}, 405 (1982)}.

\bibitem{Haldane1988}
F.~D.~M.~Haldane,
Model for a quantum Hall effect without Landau levels: Condensed-matter realization of the \textquotedblleft parity anomaly\textquotedblright,
\href{https://doi.org/10.1103/PhysRevLett.61.2015}{Phys. Rev. Lett. \textbf{61}, 2015 (1988)}.

\bibitem{Chang2013}
C.-Z.~Chang, J.~Zhang, X.~Feng, J.~Shen, Z.~Zhang, M.~Guo, K.~Li, Y.~Ou, P.~Wei, L.-L.~Wang, \textit{et al.},
Experimental observation of the quantum anomalous Hall effect in a magnetic topological insulator,
\href{https://doi.org/10.1126/science.1234414}{Science \textbf{340}, 167 (2013)}.

\bibitem{Landauer1957}
R.~Landauer,
Spatial variation of currents and fields due to localized scatterers in metallic conduction,
\href{https://doi.org/10.1147/rd.13.0223}{IBM J. Res. Dev. \textbf{1}, 223 (1957)}.

\bibitem{vanWees1988}
B.~J.~van Wees, H.~van Houten, C.~W.~J.~Beenakker, J.~G.~Williamson,
L.~P.~Kouwenhoven, D.~van der Marel, and C.~T.~Foxon,
Quantized conductance of point contacts in a two-dimensional electron gas,
\href{https://doi.org/10.1103/PhysRevLett.60.848}{Phys. Rev. Lett. \textbf{60}, 848 (1988)}.

\bibitem{Wharam1988}
D.~A.~Wharam, T.~J.~Thornton, R.~Newbury, M.~Pepper, H.~Ahmed,
J.~E.~F.~Frost, D.~G.~Hasko, D.~C.~Peacock, D.~A.~Ritchie, and G.~A.~C.~Jones,
One-dimensional transport and the quantisation of the ballistic resistance,
\href{https://doi.org/10.1088/0022-3719/21/8/002}{J. Phys. C: Solid State Phys. \textbf{21}, L209 (1988)}.

\bibitem{Kane2022}
C.~L.~Kane,
Quantized nonlinear conductance in ballistic metals,
\href{https://doi.org/10.1103/PhysRevLett.128.076801}{Phys. Rev. Lett. \textbf{128}, 076801 (2022)}.

\bibitem{TamKane2023}
P.~M.~Tam and C.~L.~Kane,
Probing Fermi sea topology by Andreev state transport,
\href{https://doi.org/10.1103/PhysRevLett.130.096301}{Phys. Rev. Lett. \textbf{130}, 096301 (2023)}.

\bibitem{YangLi2026}
F.~Yang and X.~Li,
Quantized nonlinear transport and its breakdown in Fermi gases with Berry curvature,
\href{https://doi.org/10.1103/kfwv-7wh4}{Phys. Rev. B \textbf{113}, 075431 (2026)}.

\bibitem{deJuan2017}
F.~de Juan, A.~G.~Grushin, T.~Morimoto, and J.~E.~Moore,
Quantized circular photogalvanic effect in Weyl semimetals,
\href{https://doi.org/10.1038/ncomms15995}{Nat. Commun. \textbf{8}, 15995 (2017)}.

\bibitem{Rees2020}
D.~Rees, K.~Manna, B.~Lu, T.~Morimoto, H.~Borrmann, C.~Felser,
J.~E.~Moore, D.~H.~Torchinsky, and J.~Orenstein,
Helicity-dependent photocurrents in the chiral Weyl semimetal RhSi,
\href{https://doi.org/10.1126/sciadv.aba0509}{Sci. Adv. \textbf{6}, eaba0509 (2020)}.

\bibitem{Ni2021}
Z.~Ni, K.~Wang, Y.~Zhang, O.~Pozo, B.~Xu, X.~Han, K.~Manna, J.~Paglione, C.~Felser, A.~G.~Grushin, \textit{et al.},
Giant topological longitudinal circular photo-galvanic effect in the chiral multifold semimetal CoSi,
\href{https://doi.org/10.1038/s41467-020-20408-5}{Nat. Commun. \textbf{12}, 154 (2021)}.

\bibitem{Avdoshkin2020}
A.~Avdoshkin, V.~Kozii, and J.~E.~Moore,
Interactions remove the quantization of the chiral photocurrent at Weyl points,
\href{https://doi.org/10.1103/PhysRevLett.124.196603}{Phys. Rev. Lett. \textbf{124}, 196603 (2020)}.

\bibitem{FloresCalderon2021}
R.~Flores-Calder\'on and A.~Mart\'in-Ruiz,
Quantized electrochemical transport in Weyl semimetals,
\href{https://doi.org/10.1103/PhysRevB.103.035102}{Phys. Rev. B \textbf{103}, 035102 (2021)}.

\bibitem{Peshcherenko2024}
N.~Peshcherenko, C.~Felser, and Y.~Zhang,
Quantized nonlinear Hall effect from chiral monopole,
\href{https://doi.org/10.1103/PhysRevB.110.155143}{Phys. Rev. B \textbf{110}, 155143 (2024)}.

\bibitem{MatsyshynSodemann2019}
O.~Matsyshyn and I.~Sodemann,
Nonlinear Hall acceleration and the quantum rectification sum rule,
\href{https://doi.org/10.1103/PhysRevLett.123.246602}{Phys. Rev. Lett. \textbf{123}, 246602 (2019)}.

\bibitem{SodemannFu2015}
I.~Sodemann and L.~Fu,
Quantum nonlinear Hall effect induced by Berry curvature dipole in time-reversal invariant materials,
\href{https://doi.org/10.1103/PhysRevLett.115.216806}{Phys. Rev. Lett. \textbf{115}, 216806 (2015)}.

\bibitem{Provost1980}
J.~P.~Provost and G.~Vall\'ee,
Riemannian structure on manifolds of quantum states,
\href{https://doi.org/10.1007/BF02193559}{Commun. Math. Phys. \textbf{76}, 289 (1980)}.

\bibitem{Berry1984}
M.~V.~Berry,
Quantal phase factors accompanying adiabatic changes,
\href{https://doi.org/10.1098/rspa.1984.0023}{Proc. R. Soc. Lond. A \textbf{392}, 45 (1984)}.

\bibitem{Xiao2010}
D.~Xiao, M.-C.~Chang, and Q.~Niu,
Berry phase effects on electronic properties,
\href{https://doi.org/10.1103/RevModPhys.82.1959}{Rev. Mod. Phys. \textbf{82}, 1959 (2010)}.

\bibitem{LiuGeometry2025}
T.~Liu, X.-B.~Qiang, H.-Z.~Lu, and X.~C.~Xie,
Quantum geometry in condensed matter,
\href{https://doi.org/10.1093/nsr/nwae334}{Natl. Sci. Rev. \textbf{12}, nwae334 (2025)}.

\bibitem{Haldane2004}
F.~D.~M.~Haldane,
Berry curvature on the Fermi surface: Anomalous Hall effect as a topological Fermi-liquid property,
\href{https://doi.org/10.1103/PhysRevLett.93.206602}{Phys. Rev. Lett. \textbf{93}, 206602 (2004)}.

\bibitem{Ma2019}
Q.~Ma, S.-Y.~Xu, H.~Shen, D.~MacNeill, V.~Fatemi, T.-R.~Chang, A.~M.~Mier Valdivia, S.~Wu, Z.~Du, C.-H.~Hsu, \textit{et al.},
Observation of the nonlinear Hall effect under time-reversal-symmetric conditions,
\href{https://doi.org/10.1038/s41586-018-0807-6}{Nature \textbf{565}, 337 (2019)}.

\bibitem{Kang2019}
K.~Kang, T.~Li, E.~Sohn, J.~Shan, and K.~F.~Mak,
Nonlinear anomalous Hall effect in few-layer WTe$_2$,
\href{https://doi.org/10.1038/s41563-019-0294-7}{Nat. Mater. \textbf{18}, 324 (2019)}.

\bibitem{Du2019}
Z.~Z.~Du, C.~M.~Wang, S.~Li, H.-Z.~Lu, and X.~C.~Xie,
Disorder-induced nonlinear Hall effect with time-reversal symmetry,
\href{https://doi.org/10.1038/s41467-019-10941-3}{Nat. Commun. \textbf{10}, 3047 (2019)}.

\bibitem{Gao2014}
Y.~Gao, S.~A.~Yang, and Q.~Niu,
Field induced positional shift of Bloch electrons and its dynamical implications,
\href{https://doi.org/10.1103/PhysRevLett.112.166601}{Phys. Rev. Lett. \textbf{112}, 166601 (2014)}.

\bibitem{Liu2021}
H.~Liu, J.~Zhao, Y.-X.~Huang, W.~Wu, X.-L.~Sheng, C.~Xiao, and S.~A.~Yang,
Intrinsic second-order anomalous Hall effect and its application in compensated antiferromagnets,
\href{https://doi.org/10.1103/PhysRevLett.127.277202}{Phys. Rev. Lett. \textbf{127}, 277202 (2021)}.

\bibitem{Liu2022}
H.~Liu, J.~Zhao, Y.-X.~Huang, X.~Feng, C.~Xiao, W.~Wu, S.~Lai, W.-B.~Gao,
and S.~A.~Yang,
Berry connection polarizability tensor and third-order Hall effect,
\href{https://doi.org/10.1103/PhysRevB.105.045118}{Phys. Rev. B \textbf{105}, 045118 (2022)}.

\bibitem{Wang2023}
N.~Wang, D.~Kaplan, Z.~Zhang, T.~Holder, N.~Cao, A.~Wang, X.~Zhou, F.~Zhou, Z.~Jiang, C.~Zhang, \textit{et al.},
Quantum-metric-induced nonlinear transport in a topological antiferromagnet,
\href{https://doi.org/10.1038/s41586-023-06363-3}{Nature \textbf{621}, 487 (2023)}.

\bibitem{Gao2023}
A.~Gao, Y.-F.~Liu, J.-X.~Qiu, B.~Ghosh, T.~V.~Trevisan, Y.~Onishi, C.~Hu, T.~Qian, H.-J.~Tien, S.-W.~Chen, \textit{et al.},
Quantum metric nonlinear Hall effect in a topological antiferromagnetic heterostructure,
\href{https://doi.org/10.1126/science.adf1506}{Science \textbf{381}, 181 (2023)}.

\bibitem{Rikken2001}
G.~L.~J.~A.~Rikken, J.~F\"olling, and P.~Wyder,
Electrical magnetochiral anisotropy,
\href{https://doi.org/10.1103/PhysRevLett.87.236602}{Phys. Rev. Lett. \textbf{87}, 236602 (2001)}.

\bibitem{Ideue2017}
T.~Ideue, K.~Hamamoto, S.~Koshikawa, M.~Ezawa, S.~Shimizu, Y.~Kaneko, Y.~Tokura, N.~Nagaosa, and Y.~Iwasa,
Bulk rectification effect in a polar semiconductor,
\href{https://doi.org/10.1038/nphys4056}{Nat. Phys. \textbf{13}, 578 (2017)}.

\bibitem{Tokura2018}
Y.~Tokura and N.~Nagaosa,
Nonreciprocal responses from non-centrosymmetric quantum materials,
\href{https://doi.org/10.1038/s41467-018-05759-4}{Nat. Commun. \textbf{9}, 3740 (2018)}.

\bibitem{Mandal2022}
D.~Mandal, K.~Das, and A.~Agarwal,
Chiral anomaly and nonlinear magnetotransport in time reversal symmetric Weyl semimetals,
\href{https://doi.org/10.1103/PhysRevB.106.035423}{Phys. Rev. B \textbf{106}, 035423 (2022)}.

\bibitem{Jiang2025}
Y.~Jiang, Q.~Yi, and B.~Yan,
Electrical magnetochiral anisotropy and quantum metric in chiral conductors,
\href{https://doi.org/10.1088/2053-1583/ada0b8}{2D Mater. \textbf{12}, 015020 (2025)}.

\bibitem{Fontana2025}
P.~Fontana, V.~Velasco, C.~Niu, P.~D.~Ye, P.~V.~Lopes, K.~E.~M.~de Souza,
M.~V.~O.~Moutinho, C.~Lewenkopf, and M.~B.~Silva Neto,
Quantum geometry and the electric magnetochiral anisotropy in noncentrosymmetric polar media,
\href{https://doi.org/10.1103/7nxc-j62y}{Phys. Rev. Lett. \textbf{135}, 106602 (2025)}.

\bibitem{Zhou2026}
Y.-L.~Zhou, Y.~Pan, Y.~Zhang, Y.~Liang, D.~Zeng, and Y.~Wei,
Nonlinear chiral magnetoconductivity induced by Zeeman field in magnetic Weyl semimetals,
\href{https://doi.org/10.1088/1361-648X/ae7c49}{J. Phys.: Condens. Matter \textbf{38}, 255702 (2026)}.

\bibitem{Zhong2016}
S.~Zhong, J.~E.~Moore, and I.~Souza,
Gyrotropic magnetic effect and the magnetic moment on the Fermi surface,
\href{https://doi.org/10.1103/PhysRevLett.116.077201}{Phys. Rev. Lett. \textbf{116}, 077201 (2016)}.

\bibitem{Xiang2025}
L.~Xiang, J.~Jia, F.~Xu, Z.~Qiao, and J.~Wang,
Intrinsic gyrotropic magnetic current from Zeeman quantum geometry,
\href{https://doi.org/10.1103/PhysRevLett.134.116301}{Phys. Rev. Lett. \textbf{134}, 116301 (2025)}.

\bibitem{Wan2011}
X.~Wan, A.~M.~Turner, A.~Vishwanath, and S.~Y.~Savrasov,
Topological semimetal and Fermi-arc surface states in the electronic structure of pyrochlore iridates,
\href{https://doi.org/10.1103/PhysRevB.83.205101}{Phys. Rev. B \textbf{83}, 205101 (2011)}.

\bibitem{Burkov2011}
A.~A.~Burkov and L.~Balents,
Weyl semimetal in a topological insulator multilayer,
\href{https://doi.org/10.1103/PhysRevLett.107.127205}{Phys. Rev. Lett. \textbf{107}, 127205 (2011)}.

\bibitem{Armitage2018}
N.~P.~Armitage, E.~J.~Mele, and A.~Vishwanath,
Weyl and Dirac semimetals in three-dimensional solids,
\href{https://doi.org/10.1103/RevModPhys.90.015001}{Rev. Mod. Phys. \textbf{90}, 015001 (2018)}.

\bibitem{Chang2018}
G.~Chang, B.~J.~Wieder, F.~Schindler, D.~S.~Sanchez, I.~Belopolski, S.-M.~Huang, B.~Singh, D.~Wu, T.-R.~Chang, T.~Neupert, \textit{et al.},
Topological quantum properties of chiral crystals,
\href{https://doi.org/10.1038/s41563-018-0169-3}{Nat. Mater. \textbf{17}, 978 (2018)}.

\bibitem{Gatti2020}
G.~Gatti, D.~Gos\'albez-Mart\'inez, S.~S.~Tsirkin, M.~Fanciulli, M.~Puppin, S.~Polishchuk, S.~Moser, L.~Testa, E.~Martino, S.~Roth, \textit{et al.},
Radial spin texture of the Weyl fermions in chiral tellurium,
\href{https://doi.org/10.1103/PhysRevLett.125.216402}{Phys. Rev. Lett. \textbf{125}, 216402 (2020)}.

\bibitem{Kim2025}
S.~Kim, R.~C.~McKay, N.~Bielinski, J.~Park, C.~Zhao, M.-K.~Lin, J.~A.~Hlevyack, X.~Guo, S.-K.~Mo, P.~Abbamonte, \textit{et al.},
Signatures of Kramers--Weyl fermions in the charge density wave material (TaSe$_4$)$_2$I,
\href{https://doi.org/10.1038/s43246-025-00952-7}{Commun. Mater. \textbf{6}, 227 (2025)}.

\bibitem{AversaSipe1995}
C.~Aversa and J.~E.~Sipe,
Nonlinear optical susceptibilities of semiconductors: Results with a length-gauge analysis,
\href{https://doi.org/10.1103/PhysRevB.52.14636}{Phys. Rev. B \textbf{52}, 14636 (1995)}.

\bibitem{Supplemental}
See \hyperlink{sm-first}{SM} for detailed quantum and
semiclassical derivations, Zeeman geometry and symmetry,
the cubic invariant and spin projection, static and
frequency-dependent responses, lattice calculations,
independent numerical verification, and material and
electrical readout considerations.

\bibitem{Cui2026}
R.~Cui, L.~Xiang, F.~Xu, and J.~Wang,
Dual Quantum Geometric Tensors and Local Topological Invariant,
\href{https://arxiv.org/abs/2604.09725}{arXiv:2604.09725 (2026)}.

\bibitem{RikkenTe2019}
G.~L.~J.~A.~Rikken and N.~Avarvari,
Strong electrical magnetochiral anisotropy in tellurium,
\href{https://doi.org/10.1103/PhysRevB.99.245153}{Phys. Rev. B \textbf{99}, 245153 (2019)}.

\bibitem{YangCe2021}
H.-Y.~Yang, B.~Singh, J.~Gaudet, B.~Lu, C.-Y.~Huang, W.-C.~Chiu, S.-M.~Huang, B.~Wang, F.~Bahrami, B.~Xu, \textit{et al.},
Noncollinear ferromagnetic Weyl semimetal with anisotropic anomalous Hall effect,
\href{https://doi.org/10.1103/PhysRevB.103.115143}{Phys. Rev. B \textbf{103}, 115143 (2021)}.

\bibitem{CeAlSiMagndata}
\href{https://test2.cryst.ehu.eus/magndata/index.php?index=0.1114}{MAGNDATA magnetic-structure database, entry 0.1114 (CeAlSi)},
magnetic space group $C2'$ (No.\ 5.15), based on Ref.~\cite{YangCe2021}.

\bibitem{Veldhorst2014}
M.~Veldhorst, J.~C.~C.~Hwang, C.~H.~Yang, A.~W.~Leenstra,
B.~de Ronde, J.~P.~Dehollain, J.~T.~Muhonen, F.~E.~Hudson,
K.~M.~Itoh, A.~Morello, \textit{et al.},
An addressable quantum dot qubit with fault-tolerant control fidelity,
\href{https://doi.org/10.1038/nnano.2014.216}{Nat. Nanotechnol. \textbf{9}, 981 (2014)}.

\bibitem{Palmer2015}
A.~Palmer, D.~M.~Silevitch, Y.~Feng, Y.~Wang, R.~Jaramillo,
A.~Banerjee, Y.~Ren, and T.~F.~Rosenbaum,
Sub-Kelvin magnetic and electrical measurements in a diamond anvil cell
with \textit{in situ} tunability,
\href{https://doi.org/10.1063/1.4929861}{Rev. Sci. Instrum. \textbf{86}, 093901 (2015)}.

\bibitem{WangZrTe2018}
H.~Wang, H.~Liu, Y.~Li, Y.~Liu, J.~Wang, J.~Liu,
J.-Y.~Dai, Y.~Wang, L.~Li, J.~Yan, \textit{et al.},
Discovery of log-periodic oscillations in
ultraquantum topological materials,
\href{https://doi.org/10.1126/sciadv.aau5096}{Sci. Adv. \textbf{4}, eaau5096 (2018)}.

\bibitem{LiangCdAs2015}
T.~Liang, Q.~Gibson, M.~N.~Ali, M.~Liu,
R.~J.~Cava, and N.~P.~Ong,
Ultrahigh mobility and giant magnetoresistance
in the Dirac semimetal Cd$_3$As$_2$,
\href{https://doi.org/10.1038/nmat4143}{Nat. Mater. \textbf{14}, 280 (2015)}.

\bibitem{Chung2019Density}
Y.~J.~Chung, K.~W.~Baldwin, K.~W.~West,
N.~Haug, J.~van de Wetering, M.~Shayegan,
and L.~N.~Pfeiffer,
Spatial mapping of local density variations
in two-dimensional electron systems using
scanning photoluminescence,
\href{https://doi.org/10.1021/acs.nanolett.8b05047}{Nano Lett. \textbf{19}, 1908 (2019)}.

\bibitem{Connors2022ChargeNoise}
E.~J.~Connors, J.~Nelson, L.~F.~Edge,
and J.~M.~Nichol,
Charge-noise spectroscopy of Si/SiGe quantum dots
via dynamically-decoupled exchange oscillations,
\href{https://doi.org/10.1038/s41467-022-28519-x}{Nat. Commun. \textbf{13}, 940 (2022)}.

\bibitem{Ominato2016}
Y.~Ominato and M.~Koshino,
Magnetotransport in Weyl semimetals in the quantum limit: Role of topological surface states,
\href{https://doi.org/10.1103/PhysRevB.93.245304}{Phys. Rev. B \textbf{93}, 245304 (2016)}.

\bibitem{Naik1989}
S.~Naik,
On-shell improved action for QCD with Susskind fermions and the asymptotic freedom scale,
\href{https://doi.org/10.1016/0550-3213(89)90394-5}{Nucl. Phys. B \textbf{316}, 238 (1989)}.

\bibitem{Bowman2002}
P.~O.~Bowman, U.~M.~Heller, and A.~G.~Williams,
Lattice quark propagator with staggered quarks in Landau and Laplacian gauges,
\href{https://doi.org/10.1103/PhysRevD.66.014505}{Phys. Rev. D \textbf{66}, 014505 (2002)}.

\bibitem{HeXuLaw2021}
W.-Y.~He, X.~Y.~Xu, and K.~T.~Law,
Kramers Weyl semimetals as quantum solenoids and their
applications in spin-orbit torque devices,
\href{https://doi.org/10.1038/s42005-021-00564-w}{Commun. Phys. \textbf{4}, 66 (2021)}.

\end{thebibliography}
\end{document}